\documentclass[pra,aps,
superscriptaddress,
reprint,
footinbib,
notitlepage,
twocolumn,
noamsmath,
longbibliography
]{revtex4-2} 

\usepackage{pgfkeys}
\usepackage{mathtools}
\usepackage{soul}
\usepackage{graphicx}% Include figure files
\usepackage{dcolumn}% Align table columns on decimal point
\usepackage{bm}% bold math
\usepackage{bbm}
\usepackage{hyperref}% add hypertext capabilities
\usepackage[mathlines]{lineno}% Enable numbering of text and display math
\usepackage{url}
\usepackage[dvipsnames]{xcolor}
\usepackage{slashed}

\usepackage{amsfonts}
\usepackage{graphicx}
\usepackage{hyperref}
\usepackage{comment}

\hypersetup{
	colorlinks   = true, 
	urlcolor     = blue, %Colour for external hyperlinks
	linkcolor    = blue, %Colour of internal links
	citecolor   = red %Colour of citations
}

\newcommand{\eqnref}[1]{Eq.~(\ref{#1})}
\newcommand{\figref}[1]{Fig.~\ref{#1}}
\newcommand{\sfigref}[2]{Fig.~\hyperref[#1]{\ref{#1}#2}}
\newcommand{\tabref}[1]{Table~\ref{#1}}
\newcommand{\secref}[1]{Sec.~\ref{#1}}

\newcommand{\beq}{\begin{equation}}
	\newcommand{\eeq}{\end{equation}}
\newcommand{\beqd}{\begin{equation*}}
	\newcommand{\eeqd}{\end{equation*}}

\newcommand{\expect}[1]{\left\langle #1 \right\rangle}
\newcommand{\bra}[1]{{{\langle #1 |}}}
\newcommand{\ket}[1]{{| #1 \rangle}}
\newcommand{\bpm}{\begin{pmatrix}}
	\newcommand{\epm}{\end{pmatrix}}

\newcommand{\D}[1]{\textup{d}{#1}}

\newcommand{\bcen}{\begin{center}}
	\newcommand{\ecen}{\end{center}}
\newcommand{\btab}{\begin{tabular}}
	\newcommand{\etab}{\end{tabular}}
\newcommand{\bdes}{\begin{description}}
	\newcommand{\edes}{\end{description}}

\newcommand{\bea}{\begin{eqnarray}}
	\newcommand{\eea}{\end{eqnarray}}

\newcommand{\half}{\frac{1}{2}}
\newcommand{\bary}{\begin{array}}
	\newcommand{\eary}{\end{array}}
\newcommand{\benum}{\begin{enumerate}}
	\newcommand{\eenum}{\end{enumerate}}
\newcommand{\bitem}{\begin{itemize}}
	\newcommand{\eitem}{\end{itemize}}

\newcommand{\calV}{{\cal V}}

\newcommand{\set}[1]{{\{#1\}}}

\newcommand{\SMRef}[1]{{see \cite{SM}, \protect{#1}}}

\newcommand{\Complexs}{{\mathbb{C}}}

\newcommand{\Integers}{{\mathbb{Z}}}
\newcommand{\ci}{\mathbbm{i}}
\DeclareMathOperator{\spn}{span}

\newcommand{\cZ}{\mathcal{Z}}% partition function
\newcommand{\sket}[1]{\ket{#1}_{s}}% singlet-sector kets
\newcommand{\Ztwo}{\mathbb{Z}_2}

\def\makeSM{1}
\ifdefined\makeSM
\else
\include{\jobname_SM.aux}
\fi

\newcommand{\paraheading}[1]{\noindent{\em #1:}}

\newcommand{\mytitle}{ 
Quantum Global Symmetry Constraints Equal Classical Subsystem Symmetries}
\newcommand{\authorZero}{Kshitij V.~Sharma}
\newcommand{\authorOne}{Vijay B.~Shenoy}

\begin{document}

	\title{\mytitle}

	\author{\authorZero}
	\email{sharmakshitijv@gmail.com}
	\affiliation{Centre for Condensed Matter Theory, Department of Physics, Indian Institute of Science, Bangalore 560012, India}

      \author{\authorOne}
      \email{shenoy@iisc.ac.in}
	\affiliation{Centre for Condensed Matter Theory, Department of Physics, Indian Institute of Science, Bangalore 560012, India}

	\begin{abstract}
We show that an equilibrium quantum system on a $d$-dimensional lattice, with a many-body Hamiltonian that has a global symmetry group $G$ and a Hilbert space carrying only the identity representation of $G$, i.e., the $G$-singlet sector, is equivalent to an unconstrained classical system on a $(d+1)$-dimensional lattice with a $G$ subsystem symmetry. The additional dimension is imaginary time, and the subsystem symmetry is the action of $G$ on the configuration at a fixed imaginary time. We use this equivalence to formulate a singlet Monte Carlo (SMC) approach that avoids the entangled singlet basis states by sampling the classical system without breaking the subsystem symmetry. For the singlet transverse field Ising model in $1$ and $2$ dimensions, we find a phase transition even though there is no symmetry to break in the singlet sector. The critical exponents that we compute agree with analytical results in $1$ dimension and are close to those available in the literature in $2$ dimensions. We also give the subsystem-symmetric construction for a general group (finite or compact Lie group), demonstrated with examples.
	\end{abstract}

	\maketitle

\paraheading{Introduction} Exploration of interacting quantum many-body systems has been a key research direction, with goals including understanding exotic materials (high-$T_c$ superconductors, graphene, nickelates, twisted bilayers, quantum Hall systems \cite{Lee2006,CastroNeto2009,Li2019nickelate,Cao2018,Klitzing1980,Tsui1982}) and the creation and utilization of platforms and schemes for quantum information processing (Kitaev's toric code, quantum error correction, fracton models \cite{Kitaev2003,Terhal2015,Chamon2005,Haah2011,Vijay2015,Nandkishore2019,PretkoChenYou2020}).
Central advances in this area include the classification of gapped phases of matter \cite{Kitaev2009,Ryu2010,Chen2010,Gu2009,Wen2017}. These ideas have now been extended to understanding phases induced by measurement and monitored quantum systems \cite{Skinner2019,Li2018,Fisher2023}.
Phases of matter that arise in these contexts are characterized by patterns of entanglement, and indeed the analytical and numerical approaches to the treatment of entanglement range from tensor networks \cite{Orus2014,Cirac2021} to neural quantum states \cite{Carleo2017,Carleo2019}.

Remarkably, many apparently different systems are known to be connected by dualities \cite{Seiberg2016,Cobanera2011,Radicevic2018}. For example, the transverse field Ising model on a square lattice is dual to a $\Ztwo$ gauge theory on the square lattice \cite{Radicevic2018} (\SMRef{Sec.~\ref{SM:sec:SingletConstraintDerivation}}). This exact duality operates only in a sector of the Hilbert space on either side of the duality, which on the Ising side (dubbed the \emph{singlet sector}) is the subspace of the Hilbert space that carries the identity representation of the global $\Ztwo$ Ising symmetry. In the case of the $1d$ transverse field Ising model (TFIM) at the critical point, the self-duality can be elevated to a non-invertible symmetry \cite{Aasen2016,SeibergShao2024,Shao2023,SchaferNameki2024}, the non-invertibility arising from the fact that the duality is exact only in the singlet sector. This raises a natural question: if we restrict the system to the singlet sector, how do we describe the statistical mechanics of the system, since the basis of the singlet sector is a set of entangled (GHZ-like) states? This is among many other contexts where symmetry constraints influence the physics in an essential way (e.g., \cite{Moharramipour2024,Negari2025}).

With these motivations we address the key question of treating systems with a global symmetry group $G$ (we focus on finite groups in the main text; compact Lie groups are discussed in the Supplemental Material), with the Hilbert space of the many-body system consisting only of states that belong to the identity representation of $G$, i.e., the singlet sector. Our key result is that a quantum system in thermal equilibrium, with a $G$-symmetric Hamiltonian and a $G$-singlet Hilbert space (the only representation that occurs is the identity representation) defined on a $d$-dimensional lattice, is equivalent to a classical system on a $(d+1)$-dimensional lattice with a $G$ subsystem symmetry. The additional dimension is the familiar imaginary time direction, and the subsystem symmetry corresponds to the $G$ action on the configuration at a fixed imaginary time.

After establishing this equivalence, we use it to formulate a new \emph{singlet Monte Carlo} (SMC) approach to reveal the properties of such quantum systems, despite their entangled basis states, using unconstrained classical systems with subsystem symmetry. The proposed approach involves performing additional Monte Carlo moves that help preserve the subsystem symmetry. In addition to providing a fresh approach to the study of systems with global-symmetry constraints, our work also offers interesting insights, and using the SMC approach, we provide a demonstration of a phase transition in the singlet transverse field Ising model in $1$ and $2$ dimensions although there is no symmetry to break in the singlet sector. We obtain the critical exponents numerically and compare them with known results wherever available.

To facilitate the exposition we illustrate the key idea in the first part of the paper using the transverse field Ising model, where we demonstrate the singlet formulation, SMC results, and comparison with known results. The second part of the paper contains the formulation for a general group $G$, with further examples discussed in the Supplemental Material \cite{SM}.

\paraheading{Singlet Transverse Field Ising Model (STFIM)} We begin with the transverse field Ising model restricted to the singlet sector. A particularly interesting question is to explore the nature of any quantum phase transition at zero temperature, as there is no symmetry left to break in the singlet sector. The model is defined by
    \begin{gather}
        H = -\sum_{\expect{I,J}}Z_IZ_J - g\sum_I X_I \label{eq:TFIM} \\
        \otimes_I X_I \equiv X\ , \label{eq:singlet_constraint}
    \end{gather}
where $X_I,Z_I$ are Pauli matrices at the sites $I$ of a $d$-dimensional hypercubic lattice, and $\expect{I,J}$ denotes nearest-neighbour pairs of sites.
If $\ket{\{\sigma_I\}}$ denotes the product state with $Z_I\ket{\{\sigma_I\}}=\sigma_I\ket{\{\sigma_I\}}$, the Hilbert space of the singlet transverse field Ising model (STFIM) is spanned by the states that satisfy the singlet constraint $X\ket{\psi}=\ket{\psi}$,
\begin{align}
    \sket{\{\sigma_I\}} &= \ket{\{\sigma_I\}} + \ket{\{-\sigma_I\}}\ , \nonumber\\ \ket{\{\sigma_I\}} &= \otimes_I\ket{\sigma_I}\ , \quad \sigma_I\in\{1,-1\}\ ,
\end{align}
which are (unnormalized) GHZ-like entangled states satisfying $X\sket{\{\sigma_I\}} = \sket{\{\sigma_I\}}$. Our goal is to study the thermodynamics and correlation functions of this system in equilibrium.

Our key result is that the STFIM in thermal equilibrium at inverse temperature $\beta$ is equivalent to a classical system in $d+1$ dimensions, the additional dimension being imaginary time, discretized into $L_\tau$ time slices $\ell$ with spacing $\Delta\tau=\beta/L_\tau$, with the action (this is the familiar quantum-to-classical mapping \cite{Suzuki1976}, but here with the singlet constraint)
\begin{align}
    \cZ &= \sum_{\{\sigma_{I\ell}\}} e^{-S[\{\sigma_{I\ell}\}]}\ , \nonumber\\
    S[\{\sigma_{I\ell}\}] &= -\sum_\ell\sum_{\expect{I,J}}\Delta\tau\,\sigma_{I\ell}\sigma_{J\ell} \nonumber\\ &\quad - \sum_{\ell}\ln\cosh\left(K\sum_I \sigma_{I\ell}\sigma_{I(\ell+1)}\right) \label{eqn:action_STFIM} \\
    K &= -\frac{1}{2}\ln\tanh(\Delta\tau\, g)\ , \label{eqn:K_STFIM}
\end{align}
where $\sigma_{I\ell}=\pm1$ is an Ising spin at site $I$ and time slice $\ell$. We emphasize that this classical system is unconstrained. The action $S$ has a subsystem symmetry: it is invariant under flipping all the spins $\sigma_{I\ell}$, $\forall I$, on any single time slice $\ell$ (\figref{fig:sub_symm}).

\begin{figure}
    \centerline{
    \includegraphics[width=\linewidth]{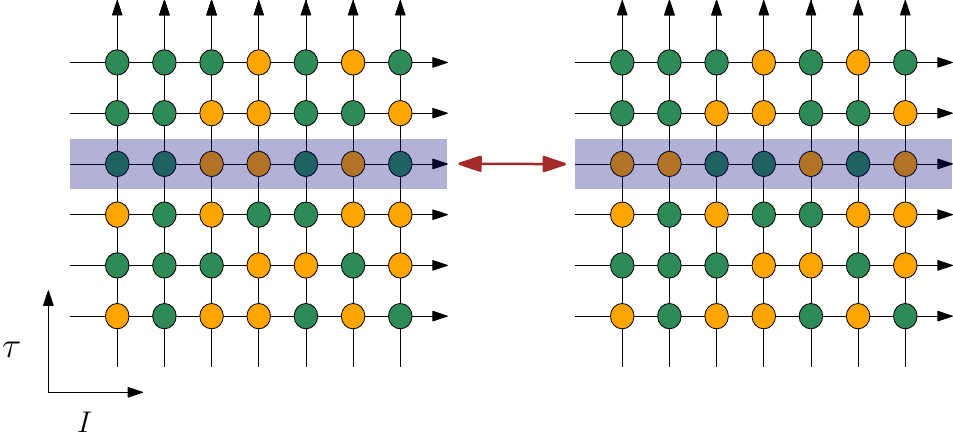}
    }
    \caption{Depiction of the $\mathbb{Z}_2$ subsystem symmetry transformation in the classical model corresponding to the $1d$ STFIM. The action is invariant under flipping all Ising spins in space ($I$) along a constant-time ($\tau$) slice, from green (orange) to orange (green). }
    \label{fig:sub_symm}
\end{figure}

To derive the classical system from the constrained TFIM, we start by noting that the TFIM has a global $\mathbb{Z}_2=\{e,f\}$ symmetry which is represented by
\begin{equation}
    R(e) =  \otimes_I\mathcal{I}_I \equiv \mathcal{I}\ ,\qquad R(f) =  \otimes_IX_I \equiv X\ ,
\end{equation}
where $f$ is the `flip' operation in $\mathbb{Z}_2$, and $\mathcal{I}$ is the identity operator on the full Hilbert space. The projector onto the subspace of the full Hilbert space carrying the identity representation is given by
\begin{align}
    P &= \frac{1}{2}\left(R(e) + R(f)\right) = \frac{1}{2}\left(\mathcal{I} + X\right)\label{eq:P1}\\
    &= \frac{1}{2}\sum_{\mu}X^\mu\ . \label{eq:P2}
\end{align}
In the second line, $\mu\in\{0,1\}$. Hence, if we take $\ket{\{\sigma_I\}}$ to be a general basis state of the full Hilbert space, the resolution of the identity in the constrained subspace is
\begin{align}
    \mathcal{I}_s = \sum_{\{\sigma_I\}}P\ket{\{\sigma_I\}}\bra{\{\sigma_I\}}P\ .
\end{align}
To write down the quantum partition function $\cZ=\mathrm{Tr}_s(e^{-\beta H})$ for the STFIM, we insert the above resolution of the identity (here and below overall constant factors are dropped, and $\ell=L_\tau$ is identified with $\ell=0$):
\begin{align}
    \cZ &= \sum_{\substack{\{\{\sigma_I\}_\ell,\\[-2pt]\lambda_\ell,\mu_\ell\}}} \prod_{\ell=0}^{L_\tau-1} \bra{\{\sigma_I\}_{\ell+1}}X^{\lambda_\ell}e^{-\Delta\tau H}X^{\mu_\ell}\ket{\{\sigma_I\}_\ell} \\
    &= \sum_{\substack{\{\{\sigma_I\}_\ell,\\[-2pt]\lambda_\ell,\mu_\ell\}}} \prod_{\ell=0}^{L_\tau-1} \bra{\{(-1)^{\lambda_\ell}\sigma_I\}_{\ell+1}}e^{-\Delta\tau H}\ket{\{(-1)^{\mu_\ell}\sigma_I\}_\ell}\ .
\end{align}
Next we split the STFIM Hamiltonian as $H = H_X+H_Z$, where $H_Z$ is the diagonal part containing the $Z$ operators and $H_X$ contains the $X$ operators. The global $\mathbb{Z}_2$ symmetry of the Hamiltonian implies the important property
\begin{align}
    H_Z(\{(-1)^{\mu_\ell}\sigma_I\}_\ell) = H_Z(\{\sigma_I\}_\ell)\ .
\end{align}
Next, we Trotterize $e^{-\Delta\tau H}\approx e^{-\Delta\tau H_X}e^{-\Delta\tau H_Z}$ (the error is $O(\Delta\tau^2)$ per time step) and pull out $H_Z$, giving
\begin{align}
    \cZ = \sum_{\substack{\{\{\sigma_I\}_\ell,\\[-2pt]\lambda_\ell,\mu_\ell\}}} \prod_{\ell=0}^{L_\tau-1}& \bra{\{(-1)^{\lambda_\ell}\sigma_I\}_{\ell+1}}e^{-\Delta\tau H_X}\ket{\{(-1)^{\mu_\ell}\sigma_I\}_\ell}\nonumber\\
    &\times e^{-\Delta\tau H_Z(\{\sigma_I\}_\ell)}\ .
\end{align}
We write $\bra{\{(-1)^{\lambda_\ell}\sigma_I\}_{\ell+1}}e^{-\Delta\tau H_X}\ket{\{(-1)^{\mu_\ell}\sigma_I\}_\ell}$ as an Ising term in the time direction. Since the single-site matrix element of $e^{\Delta\tau gX}$ is $\cosh(\Delta\tau g)$ for equal spins and $\sinh(\Delta\tau g)$ for opposite spins, it is proportional to $e^{K\sigma\sigma'}$ with $K$ given in \eqnref{eqn:K_STFIM}, so that
\beq
\begin{split}
   \bra{\{(-1)^{\lambda_\ell}\sigma_I\}_{\ell+1}}& e^{-\Delta\tau H_X}\ket{\{(-1)^{\mu_\ell}\sigma_I\}_\ell} \\
   \propto &\exp\bigg({K(-1)^{\lambda_\ell+\mu_\ell}\sum_I\sigma_{I\ell}\sigma_{I(\ell+1)} }\bigg)\ .
   \end{split}
\eeq
We note that since only the sum of $\lambda_\ell$ and $\mu_\ell$ goes into this expression, we can replace these with a single variable ($\kappa_\ell=\lambda_\ell+\mu_\ell \bmod 2$) and sum over it. The partition function then becomes
\begin{align}
    \cZ &= \sum_{\{\sigma_{I\ell}\}}\prod_{\ell=0}^{L_\tau-1}e^{-\Delta\tau H_Z(\{\sigma_I\}_\ell)}\sum_{\kappa_\ell} e^{K(-1)^{\kappa_\ell}\sum_I\sigma_{I\ell}\sigma_{I(\ell+1)}} \\
    &\propto \sum_{\{\sigma_{I\ell}\}} e^{-\sum_\ell\left[\Delta\tau H_Z(\{\sigma_I\}_\ell) - \ln\cosh\left(K\sum_I\sigma_{I\ell}\sigma_{I(\ell+1)}\right)\right]}\ ,
\end{align}
resulting in $\cZ=\sum e^{-S}$ with $S$ given in \eqnref{eqn:action_STFIM}.
The subsystem symmetry is manifest: flipping all the spins on any one time slice leaves $H_Z$ unchanged, and merely changes the sign of the argument of the (even) function $\ln\cosh$.

\paraheading{SMC Algorithm} We next develop a Monte Carlo (MC) approach for the action of \eqnref{eqn:action_STFIM} using the Metropolis algorithm \cite{LandauBinder2021}. The key challenge is to ensure that the subsystem symmetry is not broken in the Monte Carlo sampling. Breaking of the subsystem symmetry in the sampling is prevented by an additional move, which we dub an alignment flip: in addition to the usual Metropolis steps, all the spins on a fraction of the time slices, chosen at random, are flipped in every Monte Carlo sweep. The subsystem symmetry is monitored through the alignment
\beq\label{eqn:Alignment}
A(\ell) = \frac{1}{L^d} \sum_I \sigma_{I \ell} \sigma_{I(\ell+1)}\ ,
\eeq
which must satisfy $\expect{A(\ell)}=0$ (details are given in \cite{SM}, Sec.~\ref{SM:sec:MCDetails}). Alignment flips are always accepted as they are microcanonical, i.e., they leave the action unchanged.
The spatial lattice contains $L^d$ sites (the length along any axis of the $d$-dimensional lattice being $L$), and the length in the time direction is $L_\tau = rL$ where $r$ is a fixed ratio. In the $1d$ STFIM $r=2$ is used while in the $2d$ STFIM $r=1$ is used (to obtain data collapse). Setting the lattice constant $a = 1$, we see that the number of quantum spins in our model is $N_q = L^d$ and the number of spins in the corresponding classical problem is $N_c = L^d L_\tau = rL^{d+1}$.

\paraheading{SMC Results}
To study the physics in the singlet sector, we define observables that are also in the identity representation of $\Ztwo$. We define our `order' parameter as
\begin{align}
    \tilde{M} = \dfrac{1}{L^d}\left(\sum_I Z_I\right)^2,\quad \tilde{m} = \dfrac{1}{L^d}\expect{\tilde{M}}\ .
\end{align}
Near the critical point we posit that $\tilde{m}\sim |g-g_c|^{\tilde\beta}$. Similarly, we define the susceptibility as
\begin{align}
    \tilde{\chi} = \frac{1}{L^d}\left(\expect{\tilde{M}^2} - \expect{\tilde{M}}^2\right)\ ,
\end{align}
and expect that near the critical point $\tilde{\chi}\sim |g-g_c|^{-\tilde\gamma}$. We define the Binder cumulants \cite{Binder1981,LandauBinder2021} for this order parameter as
\begin{align}
    U_2(\tilde{M}) &= 1 - \dfrac{\langle {\tilde{M}}^2\rangle}{3\langle \tilde{M} \rangle^2}\ , \\
    U_4(\tilde{M}) &= 1 - \dfrac{\langle {\tilde{M}}^4\rangle}{3\langle {\tilde{M}}^2 \rangle^2}\ .
\end{align}
We use the Binder cumulants to pinpoint the critical point of the models; near the critical point $U_2(\tilde M)\sim|g-g_c|^{\Xi\nu}$, where $\nu$ is the correlation length exponent, $\xi\sim|g-g_c|^{-\nu}$.
The critical exponents extracted from the finite-size scaling collapse of the SMC data (\figref{fig:MR1dSTFIM}) match the analytical results (\tabref{tab:results1dtildem}; the analytical results for the $1d$ STFIM are obtained by a mapping to free fermions, \SMRef{Sec.~\ref{SM:sec:Analytical1dSTFIM}}). The results for the $2d$ STFIM are shown in the Supplemental Material, \figref{fig:MR2dSTFIM} (\SMRef{Secs.~\ref{SM:sec:MCDetails} and \ref{SM:sec:Analytical1dSTFIM}}). Correlation functions also closely match known results in $1d$ and $2d$ \cite{kos2016precision,poland2019conformal}. The $1d$ results can be understood from CFT results on the $2D$ plane \cite{DiFrancesco1997}, with $\mathbbm{1}^{(0,0)}$ and $\epsilon^{(\frac{1}{2},\frac{1}{2})}$ as the primary fields in the singlet sector. Although the primary field $\sigma^{(\frac{1}{16},\frac{1}{16})}$ is not itself a singlet, pairs $\sigma\sigma$ are, and it is these that enter $\tilde{M}$; with $\Delta_\sigma=\frac{1}{8}$ and $\nu=1$ this gives $\tilde\beta=2\nu\Delta_\sigma=\frac{1}{4}$ and $\tilde\gamma=\nu(1-4\Delta_\sigma)=\frac{1}{2}$.

\begin{figure}
    \centering
    \includegraphics[width=\linewidth]{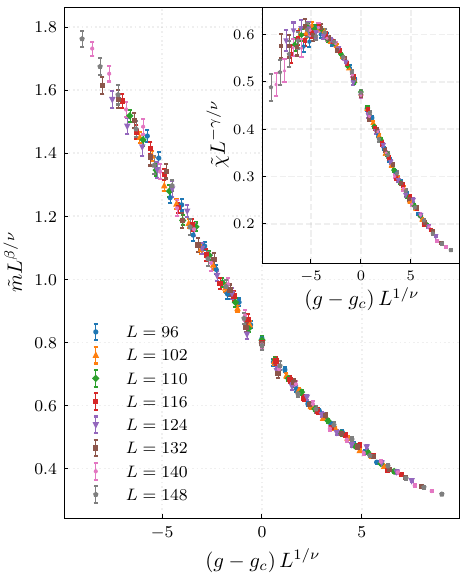}
    \caption{Finite-size scaling collapse of SMC results for the $1d$ STFIM. The critical exponents are extracted by minimizing the error on the collapse, and we obtain $\nu = 0.962,\tilde\beta = 0.242,\tilde\gamma = 0.490$.}
    \label{fig:MR1dSTFIM}
\end{figure}

\begin{table}[h]
\centering
    \begin{tabular}{c|c|c}
        Quantity & SMC & Analytical \\ \hline
        $g_c$ & 1.0 & 1.0 \\
        $\nu$  & $0.96 \pm 0.04$ & $0.993 \pm 0.001$ \\
        $\tilde\beta$ & $0.24 \pm 0.02$ & $0.247 \pm 0.001$ \\
        $\tilde\gamma$ & $0.49  \pm 0.03$ & $0.512  \pm 0.004$ \\
        $\Xi$    & $0.01 \pm 0.01$ & - \\
    \end{tabular}
    \caption{Critical point and critical exponents associated with the order parameter $\tilde{m}$ for the $1d$ STFIM, obtained from SMC and from analytical (quadrature) calculations (\SMRef{Sec.~\ref{SM:sec:Analytical1dSTFIM}}).}
    \label{tab:results1dtildem}
\end{table}

\paraheading{General Group $G$} The discussion above can be generalized to a system on a lattice with a global $G$ symmetry. We focus on a finite group $G$ with $|G|$ elements denoted by $g$, $||G||$ conjugacy classes, and irreducible representations (irreps) labelled by $a$ with associated characters $\chi_a$, and $d_a \times d_a$ representation matrices $D^a_{i_a j_a}$ (indices $i_a, j_a$ run from 1 to $d_a$).

The Hilbert space of our system is defined on a lattice with sites labelled $I$ as a tensor product $\calV = \otimes_I \calV_I$, where $\calV_I = \spn_\Complexs\set{\ket{g_I}; g_I \in G}$ is $|G|$-dimensional and carries the regular representation of $G$ at the site $I$. The basis states of $\calV$, which is $|G|^{L^d}$-dimensional, are $\ket{\set{g_I}}$. A group element $g \in G$ acts on these basis states via $R(g)$ as $R(g) \ket{\set{g_I}} = \ket{\set{g g_I}}$.

To write down models, dubbed singlet transverse field $G$ models (STF$G$M), we define the following operators at each site. Associated with every irrep $a$ and site $I$, we define the ``$Z$'' operator
\beq\label{eqn:Za}
Z^a_{i_a j_a}(I) = \sum_{g_I \in G} D^a_{i_aj_a}(g_I) \ket{g_I}\bra{g_I}
\eeq
and a projection operator
\beq\label{eqn:Pa}
P^a(I) = \frac{d_a}{|G|} \sum_{g_{I1},g_{I2}} \chi^*_{a}(g_{I1} g_{I 2}^{-1}) \ket{g_{I1}}\bra{g_{I2}}\ .
\eeq

We define a general $G$-symmetric Hamiltonian on a $d$-dimensional hypercubic lattice with nearest-neighbour couplings (generalizations are straightforward) as
\beq\label{eqn:TFGMHam}
\begin{split}
H = & \underbrace{-\sum_{a} \mathcal{J}_a \sum_{\expect{I,J}} \sum_{i_a,j_a}\left( Z^{a}_{i_a j_a}(I)^\dagger Z^a_{i_a j_a}(J) + \textup{h.~c.} \right) }_{H_Z} \\
& \underbrace{-\sum_a h_a \sum_I P^a(I)}_{H_X}\ ,
\end{split}
\eeq
where $\expect{I,J}$ are nearest neighbours. Here $H_Z$ is analogous to the $ZZ$ interaction of the TFIM, and $H_X$ is analogous to the transverse field, with $\mathcal{J}_a$ and $h_a$ being energy scales. (Note that $\sum_{i_aj_a}Z^a_{i_aj_a}(I)^\dagger Z^a_{i_aj_a}(J)=\sum_{g_I,g_J}\mathrm{tr}\left[D^a(g_I)^\dagger D^a(g_J)\right]\ket{g_I,g_J}\bra{g_I,g_J}$.) It is readily verified that $R^\dagger(g) H R(g) = H$.
For $G=\Ztwo=\{e,f\}$ the irreps are the identity and the sign irreps, $Z^{\rm sign}(I)=Z_I$, $R_I(f)=X_I=P^{\rm id}(I)-P^{\rm sign}(I)$, and \eqnref{eq:TFIM} is recovered with $\mathcal{J}_{\rm sign}=\half$, $\mathcal{J}_{\rm id}=0$ and $h_{\rm id}=-h_{\rm sign}=g$.

The singlet sector of the Hilbert space has the following (unnormalized) basis states
\beq\label{eqn:SingletBasis}
\sket{\{g_I\}} = \sum_{\mu \in G} R(\mu) \ket{\set{g_I}} = \sum_{\mu \in G} \ket{\mu \set{ g_I}}\ ,
\eeq
where $\mu \set{g_I} \equiv \set{\mu g_I}$, and $\sket{\{g_I\}}\propto P_{\mathrm{id}}\ket{\{g_I\}}$ with the projector onto the identity representation $P_{\mathrm{id}} = \frac{1}{|G|}\sum_{g}R(g)$.
The partition function at inverse temperature $\beta$ is $\cZ = \mathrm{Tr}_s(e^{-\beta H})$. It is evaluated by introducing imaginary time $\tau$ and dividing the interval $[0, \beta]$ into $L_\tau$ segments with $\Delta \tau = \frac{\beta}{L_\tau}$, with discrete imaginary times $\tau_\ell = \ell \Delta \tau, \ell = 0, \ldots, L_\tau-1$. The partition function is evaluated as
\begin{widetext}
\beq \label{eqn:GenGDerivation}
\begin{split}
    \cZ  = & \sum_{\set{\set{g_I}_\ell,\lambda_\ell, \mu_\ell}}\prod_{\ell=0}^{L_\tau-1}  \bra{\lambda_{\ell}\set{g_I}_{\ell+1}} e^{-\Delta \tau H} \ket{\mu_\ell \set{g_I}_\ell} \\
     \approx & \sum_{\set{\set{g_I}_\ell,\lambda_\ell, \mu_\ell}}\prod_{\ell=0}^{L_\tau-1}  \bra{\lambda_{\ell}\set{g_I}_{\ell+1}} e^{-\Delta \tau H_X} e^{-\Delta \tau H_Z} \ket{\mu_\ell \set{g_I}_\ell} \\
     = & \sum_{\set{\set{g_I}_\ell,\lambda_\ell, \mu_\ell}}\prod_{\ell=0}^{L_\tau-1}  \bra{\lambda_{\ell}\set{g_I}_{\ell+1}} e^{-\Delta \tau H_X}\ket{\mu_\ell \set{g_I}_\ell} e^{- \Delta \tau H_Z(\{g_I\}_\ell)} \\
     = & \sum_{\set{\set{g_I}_\ell,\lambda_\ell, \mu_\ell}} \prod_{\ell = 0}^{L_\tau -1} e^{-\sum_{I} \sum_{a} K_a \chi^*_a(\lambda_\ell g_{I(\ell+1)} g^{-1}_{I \ell} \mu^{-1}_\ell)} e^{-\Delta \tau H_Z(\set{g_I}_\ell)} \\
     \propto & \sum_{\set{\set{g_I}_\ell}} e^{-\sum_{\ell = 0}^{L_\tau-1} \left(\Delta \tau H_Z(\set{g_I}_\ell) + F(\set{g_I}_{\ell+1}, \set{g_I}_{\ell}) \right)}
\end{split}
\eeq
\end{widetext}
which provides an effective classical system in $d+1$ dimensions with a subsystem symmetry where the transformation at any $\tau_\ell$ that takes $\set{g_I}_\ell \to \set{g g_I}_\ell$ leaves the action in the exponent unchanged. In the first line of the manipulations above, we introduced at every $\tau_\ell$ operators proportional to the identity in the singlet space, $P_{\mathrm{id}}\ket{\set{g_I}_\ell}\bra{\set{g_I}_\ell}P_{\mathrm{id}}\propto\sum_{\mu_\ell, \lambda_\ell}\ket{\mu_{\ell} \set{g_I}_\ell}\bra{\lambda_\ell \set{g_I}_\ell}$ (the labels $\lambda_\ell$ having been shifted by one time step). The second line carries out the Trotter approximation incurring an error of $O(\Delta \tau^2)$ per time step. The third line uses the fact that $H_Z$ is diagonal in the $\ket{g_I}$ basis and is $G$ invariant. The fourth line uses $\bra{\lambda_\ell g_{I(\ell+1)}} e^{\Delta \tau \sum_{a} h_a P^a(I)}\ket{\mu_\ell g_{I\ell}} = e^{-\sum_a K_a \chi^*_a(\lambda_\ell g_{I(\ell+1)} g^{-1}_{I \ell} \mu_\ell^{-1})}$, where $K_a$ are quantities determined by $\Delta\tau h_a$ (\SMRef{Sec.~\ref{SM:sec:GenGRels}}). The fifth line uses the fact that the summand depends on $\lambda_\ell$ and $\mu_\ell$ only through $\mu^{-1}_\ell \lambda_\ell$, which eliminates one of the two sums over $G$ (hence the proportionality $\propto$ in going from the fourth line to the fifth), and performing the remaining sum over $\kappa_\ell=\mu_\ell^{-1}\lambda_\ell$ provides the function $F(\set{g_I}_{\ell+1}, \set{g_I}_\ell)$, defined by $e^{-F(\set{g_I}_{\ell+1}, \set{g_I}_\ell)}=\sum_{\kappa \in G}e^{-\sum_I\sum_aK_a\chi^*_a(\kappa\, g_{I(\ell+1)}g^{-1}_{I\ell})}$ (analogous to the derivation of \eqnref{eqn:action_STFIM}, where $F=-\ln\cosh(K\sum_I\sigma_{I\ell}\sigma_{I(\ell+1)})$). As shown in \cite{SM}, Sec.~\ref{SM:sec:GenGRels}, $F$ has the property that $F(g \set{g_I}_{\ell+1}, \set{g_I}_\ell) = F( \set{g_I}_{\ell+1}, g\set{g_I}_\ell) = F(\set{g_I}_{\ell+1}, \set{g_I}_\ell), \forall g \in G$, which provides the subsystem symmetry ($g$ action on all sites at $\tau_\ell$) for the classical model in $(d+1)$ dimensions. (For $G=\Ztwo$ one finds $K_{\rm sign}=-K$ with $K$ of \eqnref{eqn:K_STFIM}.)
Specific models, including the $V_4=\Ztwo\times\Ztwo$ Ashkin--Teller--Potts model \cite{PhysRevB.24.5229}  and a model with $S_3$ symmetry \cite{PhysRevB.28.2785,potts1952some}  (for which the regular representation is not needed), are worked out in \cite{SM}, Sec.~\ref{SM:sec:SpecificModels}.

The singlet Monte Carlo method can also be generalized to an arbitrary group. The Metropolis step in this case will involve changing $g_{I\ell}$ to another randomly chosen group element $\tilde{g}_{I\ell}$, and $\tilde{g}_{I\ell}$ may be accepted via the usual Metropolis scheme. This requires the classical weights to be positive, which restricts the allowed $h_a$ (\SMRef{Sec.~\ref{SM:sec:GenGRels}}). The alignment in this case is a bit more involved: one can define an alignment measure using any non-identity irreducible representation $a$,
\beqd
A_{i_a j_a}(\ell) = \frac{1}{L^d} \sum_I D^a_{i_a j_a}(g_{I(\ell+1)} g^{-1}_{I\ell})\ .
\eeqd
Subsystem symmetry demands that $\expect{A_{i_a j_a}(\ell)} = 0$. This can be achieved by adapting alignment flips, where every configuration at imaginary time slice $\ell$ is changed as $\set{g_I}_\ell \to \set{g g_I}_\ell$, where $g$ is a random group element. Implementation of these ideas will be taken up elsewhere.

\paraheading{Summary} The method developed here treats Hilbert-space symmetry constraints: the quantum statistical mechanics of a system restricted to the $G$-singlet sector is equivalent to that of a classical system in one higher dimension with a $G$ subsystem symmetry. This also establishes that a certain class of classical subsystem-symmetric problems has the same phase diagram and the same class of critical points as the corresponding singlet quantum problems.

\noindent
{\em Acknowledgement:}
The authors thank Nandagopal Manoj and Bhadaru Phani Parasar for insightful discussions. VBS thanks Kartik Chhajed and Kunal Verma for preliminary calculations. This work is supported by ANRF, India.

\bibliography{ref}

\ifdefined\makeSM

%%%%%%%%%%%%%%%%%%%%%%%%%%%%%%%%%%%%%%%%%%%
\newwrite\tempfile
\immediate\openout\tempfile=junkSM.\jobname
\immediate\write\tempfile{\thepage }
\immediate\closeout\tempfile
%%%%%%%%%%%%%%%%%%%%%%%%%%%%%%%%%%%%%%%%%%%

\clearpage

\newpage

\appendix

\renewcommand{\appendixname}{}
\renewcommand{\thesection}{{S\arabic{section}}}
\renewcommand{\thefigure}{S\arabic{figure}}
\renewcommand{\thesubsection}{\thesection.\arabic{subsection}}
\renewcommand{\theequation}{\thesection.\arabic{equation}}

\setcounter{page}{1}
\setcounter{figure}{0}

\begin{widetext}

\maketitle

\centerline{\bf Supplemental Material}
\medskip
\centerline{for}
\medskip
\centerline{\large{\bf \mytitle}}
\medskip
\centerline{by \authorZero~ and \authorOne}
\bigskip
\end{widetext}

\clearpage
\newpage

\bigskip

\section{Deriving the Singlet Constraint from Duality}
\label{SM:sec:SingletConstraintDerivation}
We start by considering the $\mathbb{Z}_2$ gauge theory model in $2d$ on the square lattice with periodic boundary conditions. Note that the Ising spins lie at the centres of the edges (see \figref{fig:duality_lattice}).
\begin{align}
    H = -g\sum_pB_p -\sum_IX_I~,\quad B_p = \prod_{I\in p}Z_I \ .
\end{align}
Note that $I$ runs over edges and $p$ over plaquettes. The periodic boundary conditions give one constraint, and we impose the Gauss law, giving
\begin{align}
    \prod_pB_p &= \mathcal{I} \label{eqn:Bconstraint} \\
    \prod_{I\in s}X_I &= \mathcal{I}~,~~\forall~s \label{eqn:Gausslaw}
\end{align}
In \eqnref{eqn:Gausslaw}, $s$ stands for an arbitrary site of the lattice and $I\in s$ runs over the edges meeting at $s$. We consider the following mapping of the Pauli matrices to the Pauli matrices of Ising spins (denoted with a bar) sitting at the centre of each plaquette in this construction,
\begin{align}
    &X_I = \bar{Z}_{\bar{I}}\bar{Z}_{\bar{J}} \label{eqn:XtoZZ} \\
    &B_p = \bar{X}_{\bar{I}}\ . \label{eqn:BtoX}
\end{align}
Note that in \eqnref{eqn:XtoZZ} $\bar{I},\bar{J}$ are the coordinates of the sites that are on either side of the edge $I$, and in \eqnref{eqn:BtoX} $\bar{I}$ is the coordinate of the site at the centre of the plaquette $p$. One can verify that the operator algebra is preserved by this transformation \cite{Cobanera2011,Radicevic2018}. Writing the Hamiltonian in terms of the new degrees of freedom we get
\begin{align}
    \bar{H} = -g\sum_{\bar{I}}\bar{X}_{\bar{I}} - \sum_{\expect{\bar{I},\bar{J}}}\bar{Z}_{\bar{I}}\bar{Z}_{\bar{J}}\ .
\end{align}
This is the Hamiltonian of the TFIM in $2d$ with periodic boundary conditions (\eqnref{eq:TFIM}, with the bars dropped). Then the Gauss law constraint is satisfied automatically since each $\bar{Z}_{\bar{I}}$ appears twice in the product in \eqnref{eqn:Gausslaw} and $\bar{Z}_{\bar{I}}^2 = \mathcal{I}$, while \eqnref{eqn:Bconstraint} gives us
\begin{align}
    \otimes_{\bar{I}}\bar{X}_{\bar{I}} = \mathcal{I}\ , \label{eqn:singletconstraint}
\end{align}
which is the singlet constraint $X\ket{\psi}=\ket{\psi}$ of the main text, with $X$ defined in \eqnref{eq:singlet_constraint}. The above equation requires that the TFIM be solved in this restricted Hilbert space for the duality between the two models to hold exactly. The constraints also allow the matching of the ground-state degeneracies at both ends of the phase diagram (\figref{fig:duality_phase}).

\begin{figure*}
    \centering
    \includegraphics[width=0.62\textwidth]{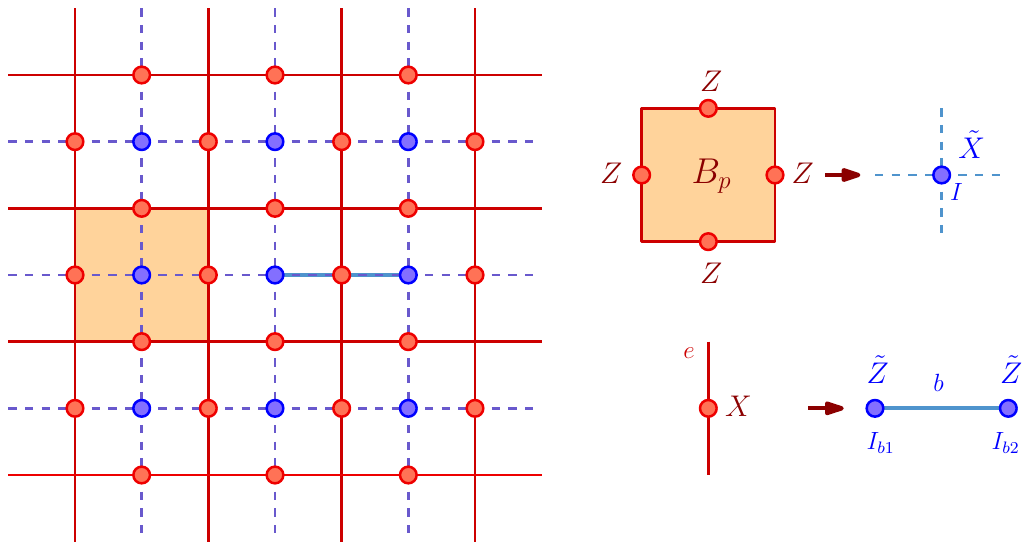}\\[1.5em]
    \includegraphics[width=0.62\textwidth]{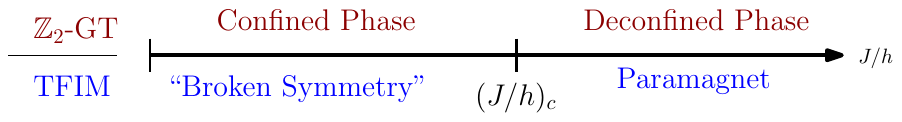}
    \caption{Duality between the $\mathbb{Z}_2$ gauge theory (red, spins on the edges of the square lattice) and the TFIM (blue, spins on the sites of the dual lattice, drawn dashed); the tilde in the figure denotes the dual (barred) operators of the text. \emph{Top:} a plaquette $p$ of the original lattice corresponds to a dual lattice site $\bar I$ and an edge $I$ to a dual lattice bond; $B_p=\prod_{I\in p}Z_I$ maps to $\bar X_{\bar I}$ and $X_I$ maps to $\bar Z_{\bar I}\bar Z_{\bar J}$ (\eqnref{eqn:XtoZZ}, \eqnref{eqn:BtoX}). \emph{Bottom:} the correspondence of the phases as a function of $g$ (the ratio of the plaquette to the edge coupling): the confined phase of the gauge theory corresponds to the symmetry-broken phase of the TFIM, and the deconfined phase to the paramagnet. The duality is valid in the constrained Hilbert space.}
    \label{fig:duality_lattice}
    \label{fig:duality_phase}
\end{figure*}

\section{SMC Details}
\label{SM:sec:MCDetails}
The general method used to perform the MC calculations is the Metropolis algorithm \cite{LandauBinder2021}. Since the autocorrelation times for the STFIM were longer than for the corresponding TFIM at all values of $g$, longer SMC runs were needed to obtain small error bars. In addition to the usual Metropolis single-spin flips, we introduce an `alignment' flip step, which is the key novelty of the algorithm. It is a microcanonical step, hence it is accepted every time. It ensures that the subsystem symmetry of the STFIM is not broken. A Monte Carlo sweep consists of the following.
\begin{enumerate}
    \item Pick a random spin and calculate the change $\Delta S$ in the action of \eqnref{eqn:action_STFIM} if it is flipped.
    \item With probability $\min\{1,e^{-\Delta S}\}$ flip the spin.
    \item Repeat the process until, on average, each spin has been visited once.
\end{enumerate}
\emph{Alignment step.} In every Monte Carlo sweep, perform $f_AL_\tau$ alignment flips: each time, randomly select a constant-time slice and flip all the spins in it. Note that $L^dL_\tau$ SMC steps are performed in every SMC sweep, which is the unit of time in SMC operations.

\paragraph*{Alignment sampling.} The subsystem symmetry is monitored by the alignment
\begin{align}
    A(\ell) \equiv \dfrac{1}{L^d}\sum_I\sigma_{I\ell}\sigma_{I(\ell+1)}\ .\label{eq:alignment}
\end{align}
Since flipping all the spins on a time slice $\ell$ takes $A(\ell)\to-A(\ell)$, we require that any Monte Carlo scheme has $\expect{A(\ell)} = 0$, $\forall~ \ell$. The alignment $A(\ell)$ for the $2d$ STFIM is shown in \figref{fig:align2dSTFIM}; $\expect{A(\ell)}\approx 0$ for all $\ell$ confirms that the alignment sampling keeps the subsystem symmetry intact.

We show agreement of SMC results on the $1d$ STFIM with exact diagonalization (ED) for small values of $L$ for which ED can be performed on the full system using reasonable resources. We find that the fraction $f_A$, defined as the ratio of the number of alignment flips per sweep to $L_\tau$, gives good agreement (\figref{fig:edmc1dSTFIM}) and restores the subsystem symmetry for $f_A=0.7$.
\begin{figure}
    \centering
    \includegraphics[width=0.95\linewidth]{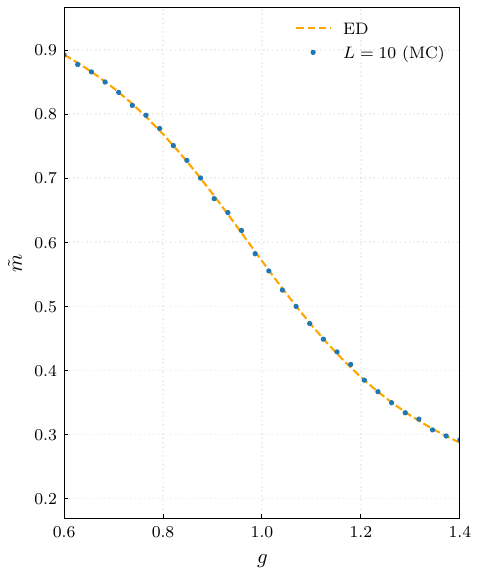}
    \caption{SMC results for the $1d$ STFIM ($L=10$) compared with exact diagonalization (ED) results, showing good agreement for the chosen value $f_A=0.7$.}
    \label{fig:edmc1dSTFIM}
\end{figure}

\begin{figure}
    \centering
    \includegraphics[width=0.95\linewidth]{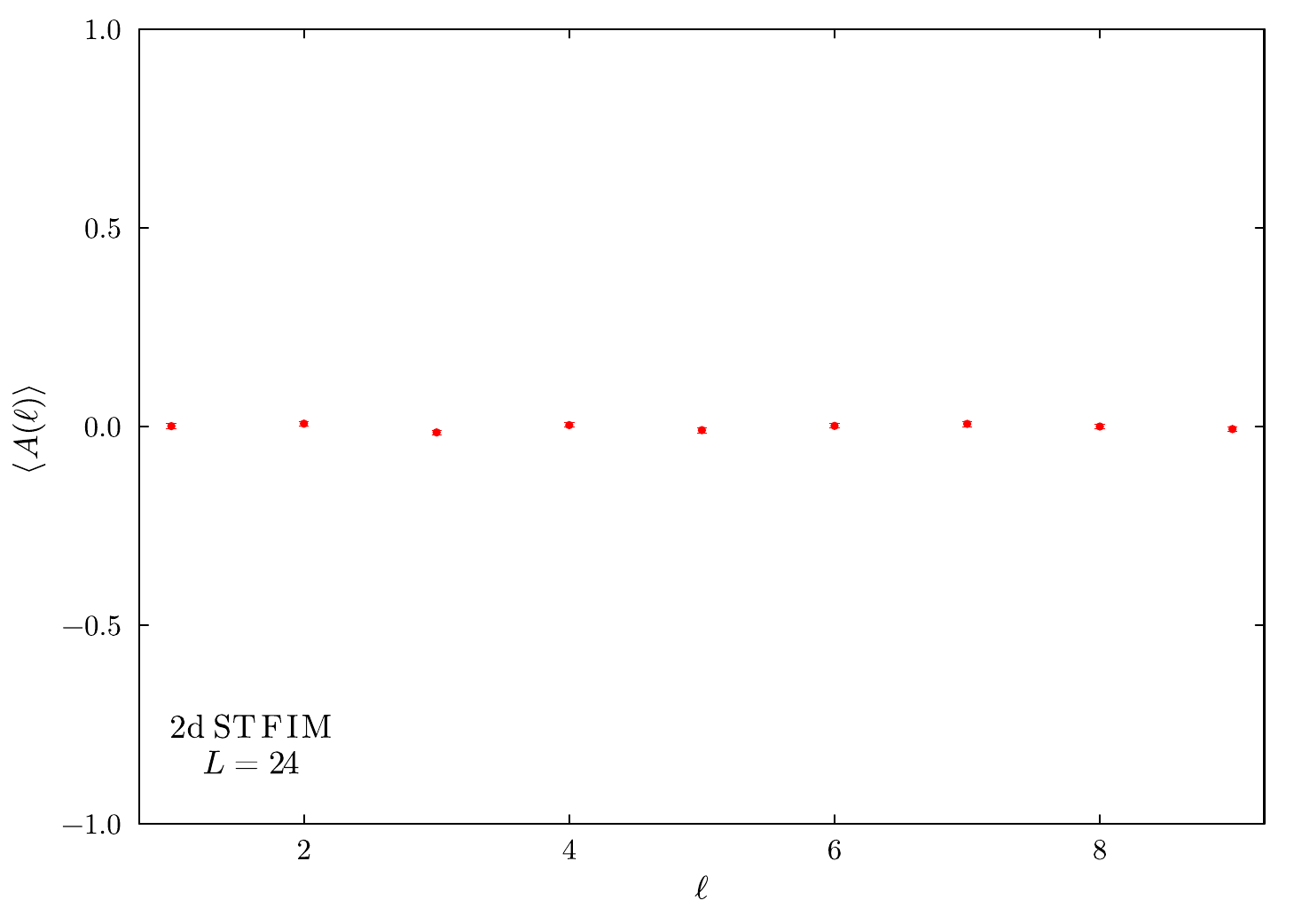}
    \caption{SMC results for the $2d$ STFIM ($L=24$) showing that the alignment sampling keeps the subsystem symmetry intact, i.e., $\expect{A(\ell)}\approx0$ for all time slices $\ell$ shown.}
    \label{fig:align2dSTFIM}
\end{figure}

\paragraph*{Determination of $g_c$ and $\nu$.} The critical point $g_c$ is determined by the Binder cumulant collapses shown in \figref{fig:U4_1dSTFIM} ($1d$ STFIM, $U_4$) and \figref{fig:U2_2dSTFIM} ($2d$ STFIM, $U_2$); the insets show the dependence on the ratio $L_\tau/L$. The scaling collapse for the $2d$ STFIM, which is needed to determine $g_c$ and $\nu$, is shown in \figref{fig:MR2dSTFIM}. The $2d$ results (\tabref{tab:results2dtildem}) are close to the literature values $\nu\approx0.630$, $\tilde\beta\approx0.653$ and $\tilde\gamma\approx-0.046$ \cite{kos2016precision,poland2019conformal}. The quoted errors reflect only the quality of the scaling collapse, and more extensive calculations are required for accurate matching.
\begin{figure}
    \centering
    \includegraphics[width=0.95\linewidth]{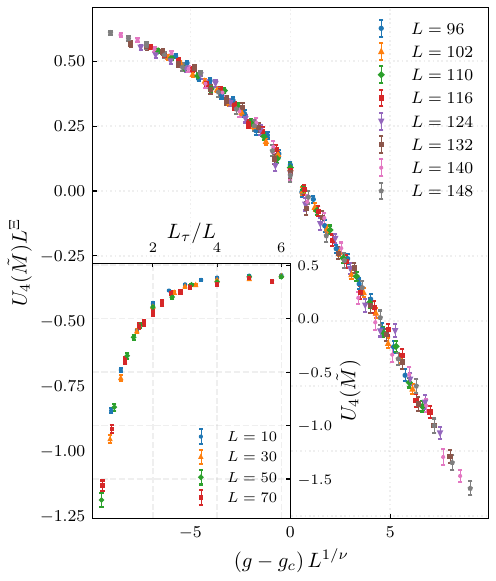}
    \caption{Binder cumulant $U_4(\tilde M)$ collapse for the $1d$ STFIM. The inset shows the dependence on $L_\tau/L$.}
    \label{fig:U4_1dSTFIM}
\end{figure}
\begin{figure}
    \centering
    \includegraphics[width=0.95\linewidth]{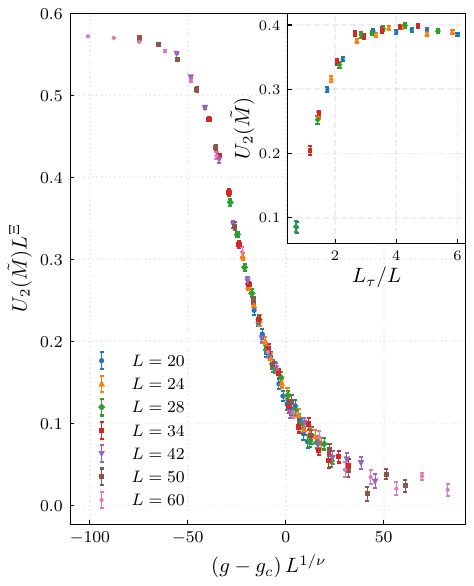}
    \caption{Binder cumulant $U_2(\tilde M)$ collapse for the $2d$ STFIM. The inset shows the dependence on $L_\tau/L$.}
    \label{fig:U2_2dSTFIM}
\end{figure}
\begin{figure}
    \centering
    \includegraphics[width=0.95\linewidth]{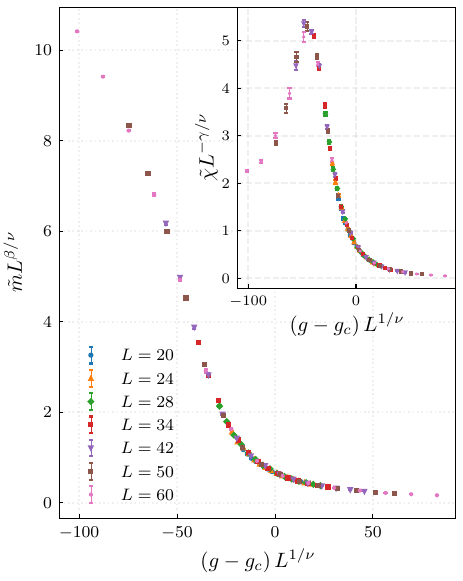}
    \caption{Finite-size scaling collapse of SMC results for the $2d$ STFIM. The critical exponents are extracted by minimizing the error on the collapse, and we obtain $\nu = 0.600,\tilde\beta = 0.583,\tilde\gamma = 0.032$.}
    \label{fig:MR2dSTFIM}
\end{figure}

\begin{table}[h]
\centering
    \begin{tabular}{c|c}
        Quantity & SMC \\ \hline
        $g_c$ & 3.06 \\
        $\nu$  & $0.600\pm0.008$ \\
        $\tilde{\beta}$  & $0.58\pm0.03$ \\
        $\tilde{\gamma}$ & $0.03\pm0.04$ \\
        $\Xi$  & $-0.03\pm0.04$ \\
    \end{tabular}
    \caption{Critical point and critical exponents associated with the order parameter $\tilde{m}$ for the $2d$ STFIM, obtained from SMC.}
    \label{tab:results2dtildem}
\end{table}

\section{STFIM: Analytical Approach}
\label{SM:sec:Analytical1dSTFIM}

\subsection{Exact Solution for the \texorpdfstring{$1d$}{1d} STFIM}
\label{SM:sec:Exact1dSTFIM}
\subsubsection{Jordan--Wigner Transformation}
For convenience we perform the unitary transformation
\begin{align}
    U = e^{\ci\frac{\pi}{4}Y}
\end{align}
on the space of each spin, taking
\begin{align}
    X&\to Z' \\
    Z&\to -X'
\end{align}
(primes denote operators in the rotated frame, and $\expect{\cdots}'$ the corresponding expectation values) in order to bring the Hamiltonian of \eqnref{eq:TFIM} to the form
\begin{align}
    H = -\sum_{\expect{I,J}}X'_IX'_J - g\sum_I Z'_I\ .
    \label{eq:H_rotated}
\end{align}
It is crucial to note that the Hamiltonian is defined with periodic boundary conditions, and the constraint becomes $\otimes_I Z'_I=\mathcal{I}$. Then, in terms of the raising and lowering operators $S^+ = \frac{1}{2}\left(X'+\ci Y'\right)$ and $S^- = \frac{1}{2}\left(X'-\ci Y'\right)$, we define the fermionic operators
\begin{align}
c_I^\dagger &= \left(\prod_{J=0}^{I-1}Z'_J\right)S^-_I \ , \\
c_I &= \left(\prod_{J=0}^{I-1}Z'_J\right)S^+_I
\end{align}
to perform the Jordan--Wigner transformation. After substituting in the fermionic operators we get
\begin{align}
    H &= -\sum_{I=0}^{L-2} (c_I^{\dagger}-c_I)(c_{I+1}^{\dagger}+c_{I+1})- g\sum_{I=0}^{L-1} (1- 2\hat{n}_I) \nonumber\\&\quad-  e^{\ci \pi\sum_{J=0}^{L-2}\hat{n}_J}(c^\dagger_{L-1} + c_{L-1})(c_0^\dagger+c_0)\ .
\end{align}
The last (boundary) term
\begin{align}
    H_{\mathrm{boundary}} = - e^{\ci\pi\sum_{J=0}^{L-2}\hat{n}_J}(c^\dagger_{L-1} + c_{L-1})(c_0^\dagger+c_0)
\end{align}
must be treated carefully. We note that we are interested in solving the TFIM in the `even' parity sector, which is selected by the constraint
\begin{align}
    \otimes_{I}Z'_I=e^{\ci\pi\sum_{I=0}^{L-1}\hat{n}_I} = \mathcal{I}\ .
\end{align}
Hence we can perform the following manipulation
\begin{widetext}
\begin{align}
    H_{\mathrm{boundary}} &= - e^{\ci\pi\sum_{J=0}^{L-2}\hat{n}_J}(c^\dagger_{L-1} + c_{L-1})(c_0^\dagger+c_0)\, e^{\ci\pi \sum_{J=0}^{L-1}\hat{n}_J}\nonumber \\
    &= + (c^\dagger_{L-1} - c_{L-1})(c_0^\dagger+c_0)\ .
\end{align}
\end{widetext}
To restore lattice translational symmetry, we impose anti-periodic boundary conditions ($c_L=-c_0$), finally leaving us with the Hamiltonian
\begin{align}
    H = &-\sum_{I=0}^{L-1} (c_I^{\dagger}-c_I)(c_{I+1}^{\dagger}+c_{I+1})- g\sum_{I=0}^{L-1} (1- 2\hat{n}_I)\ .
\end{align}

Let us calculate all quadratic expectation values for this Hamiltonian. We first perform a Fourier transformation of the fermionic operators to momentum space using
\begin{align}
    c_I = \dfrac{1}{\sqrt{L}}\sum_K e^{\ci KI}c_K\ .
\end{align}
Since we want $c_L = \dfrac{1}{\sqrt{L}}\sum_K e^{\ci KL} c_K = -c_0$, for even $L$ we take $K\in \{-\pi + \pi/L,-\pi + 3\pi/L,\dots,\pi-\pi/L\}$. Now $e^{\ci KL} = -1$ for all $K$, which satisfies the anti-periodicity condition. After taking the Fourier transform of the Hamiltonian we get
\begin{widetext}
\begin{align}
    H = \sum_K \Big[(\cos K - g)\left(1-2c_K^\dagger c_K\right) - \ci\sin K\left(c_K^\dagger c_{-K}^\dagger + c_Kc_{-K}\right)\Big]\ .
\end{align}
\end{widetext}
We now make the following Bogoliubov transformation \cite{Sachdev2011}, where $u_K = \cos{(\theta_K/2)}$ and $v_K = \sin{(\theta_K/2)}$,
\begin{align}
    c_K = u_Kd_K + \ci v_K d_{-K}^\dagger\ .
\end{align}
We choose $\theta_K$ such that $H$ becomes diagonal in this new basis, giving us the following form of the Hamiltonian,
\begin{align}
    H = \sum_{K} \varepsilon(K) \left(d_K^\dagger d_K - \frac{1}{2}\right)\ .
\end{align}
The energy $\varepsilon(K)$ is given by
\begin{align}
    \varepsilon(K) = 2\sqrt{1+g^2-2g\cos{K}}\ ,
\end{align}
with the following condition on $\theta_K$,
\begin{align}
    \tan{\theta_K} = \dfrac{\sin K}{g-\cos K}\ ,
\end{align}
where $\theta_K$ is the angle (in $(-\pi,\pi]$) of the point $(g-\cos K,\sin K)$.

\subsection{Correlation Functions}
Since $\varepsilon(K) \ge 0$ we see that the ground state at an arbitrary value of $g$ is the vacuum of the $d_K$ fermions. Let us define two new operators $A_I$ and $B_I$, whose expectation values we will find in this ground state:
\begin{align}
    A_I &= c^\dagger_I+c_I = \Big(\prod_{J<I}Z'_J\Big)X'_I\ ,\\
    B_I &= c^\dagger_I-c_I = -\ci\Big(\prod_{J<I}Z'_J\Big)Y'_I\ .
\end{align}
Using Wick's theorem we can calculate all correlation functions for the spins in terms of the above operators. Specifically,
\begin{align}
    &\expect{A_IA_J}'=\delta_{I,J}\ ,\\
    &\expect{B_IB_J}'=-\delta_{I,J}\ ,\\
    &\expect{B_IA_J}' = -\frac{1}{L}\sum_K e^{-\ci K(I-J)}e^{\ci \theta_K}\ .\label{eq:biaj}
\end{align}
\subsubsection{Expectation Values of Operators with \texorpdfstring{$Z$}{Z}}
We wish to calculate the following correlation, corresponding to the Hamiltonian in \eqnref{eq:TFIM}. Written in terms of the $A$ and $B$ operators (using $X'_IX'_{I+1}=B_IA_{I+1}$) it becomes
\begin{widetext}
\begin{align}
    \expect{Z_IZ_J} = \expect{X'_IX'_J}' = \expect{B_IA_{I+1}B_{I+1}\cdots B_{J-1}A_J}'\ ,\quad I<J\ .
\end{align}
\end{widetext}
This can be evaluated as a determinant of the 2-point correlations listed above (Wick's theorem). Further, we can write $\tilde{m}$ in terms of the above correlation as
\begin{align}
    \tilde{m} = \frac{1}{L^2}\sum_{I,J} \expect{Z_IZ_J}\ .
\end{align}
We can also write $\tilde{\chi}$ as
\begin{align}
    \tilde{\chi} = \frac{1}{L^3}\sum_{I,J,I',J'}\left(\expect{Z_IZ_JZ_{I'}Z_{J'}} - \expect{Z_IZ_J}\expect{Z_{I'}Z_{J'}}\right)\ .
\end{align}
The above four-spin correlator can also be evaluated as a determinant of 2-point correlators.
\subsubsection{Expectation Values of Operators with \texorpdfstring{$X$}{X}}
We can also look at expectation values of the $X$ operator in the restricted subspace, since $X_I$ commutes with $X$ of \eqnref{eq:singlet_constraint}. Using $X_I\to Z'_I = A_IB_I$,
\begin{align}
    \expect{X_I} = \expect{Z'_I}' = \expect{A_IB_I}'\ .
\end{align}
We observe that in the limit $L\to\infty$ the summation in \eqnref{eq:biaj} turns into an integral and we can solve it exactly at the critical point ($g=1$), giving
\begin{align}
    \expect{X_I}_{g=1} = \frac{2}{\pi}\ .
\end{align}
We verify the above result with the SMC calculation shown in \figref{fig:XX1dSTFIM2dSTFIM} and find that for the $1d$ STFIM, \begin{align} \expect{X_0}^{\mathrm{SMC}}_{g=1} = 0.6361 \pm 3\times 10^{-4}\ . \end{align} We can also study the quantity
\begin{align}
    \expect{X_IX_J} = \expect{Z'_IZ'_J}'= \expect{A_IB_IA_JB_J}'\ .
\end{align}
At the critical point we have
\begin{align}
    \expect{X_IX_J}_{g=1} = \frac{4}{\pi^2}\left(1 + \frac{1}{4(J-I)^2-1}\right) + \delta_{I,J}\ ,\label{eq:1dXX}
\end{align}
(in the thermodynamic limit; the first term is to be read as zero for $I=J$).

\subsection{Numerical Results from Quadrature Calculations and Verification with Monte Carlo Simulations}
We can also write down the corresponding classical estimators for the $X$ operators. Carrying out the sum over $\kappa_\ell$, with $\Lambda(I,\ell) = 2K\sigma_{I\ell}\sigma_{I(\ell+1)}$, we find
\begin{align}
    \expect{X_I} &= \Big\langle\dfrac{\cosh{\left(KL^dA(\ell) - \Lambda(I,\ell)\right)}}{\cosh{(KL^dA(\ell))}}\Big\rangle\ ,\\
    \expect{X_IX_J} &= \Big\langle\dfrac{\cosh{\left(KL^dA(\ell) - \Lambda(I,\ell)-\Lambda(J,\ell)\right)}}{\cosh{(KL^dA(\ell))}}\Big\rangle\ ,
\end{align}
where the average on the right is over the classical MC ensemble.
We compute \eqnref{eq:1dXX} using Monte Carlo simulations and find the result shown in \figref{fig:XX1dSTFIM2dSTFIM}.
\begin{figure}
    \centering
    \includegraphics[width=0.95\linewidth]{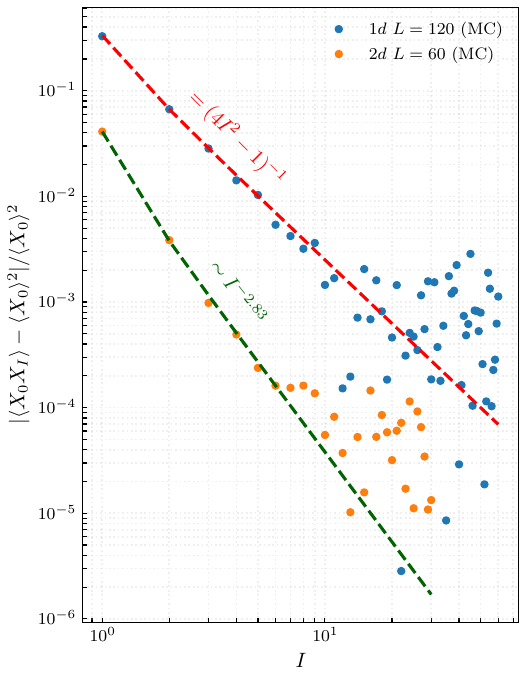}
    \caption{SMC results for the correlation function $\frac{\expect{X_0X_I} - \expect{X_0}^2}{\expect{X_0}^2}$ at the critical point for the $1d$ STFIM and the $2d$ STFIM. For the $1d$ STFIM we show that the SMC results match the analytical result \eqnref{eq:1dXX}. For the $2d$ STFIM the obtained data is consistent with the $3d$ Ising CFT result $\frac{\expect{X_0X_I} - \expect{X_0}^2}{\expect{X_0}^2} \sim I^{-2.83}$ \cite{kos2016precision,poland2019conformal}, shown by the dashed line.}
    \label{fig:XX1dSTFIM2dSTFIM}
\end{figure}
Further, we calculate the critical exponents $\nu,\tilde\beta$ and $\tilde\gamma$ for the $1d$ STFIM using finite-size scaling methods on quadrature calculations of $\tilde{m}$ and $\tilde{\chi}$ (\figref{fig:MR1dSTFIMquad}).
\begin{figure}
    \centering
    \includegraphics[width=0.95\linewidth]{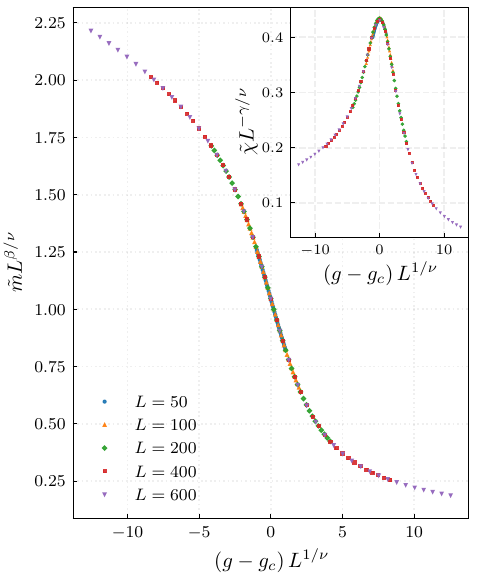}
    \caption{Finite-size scaling collapse of quadrature calculations for the $1d$ STFIM. The critical exponents are extracted by minimizing the error on the collapse, and we obtain $\nu = 0.993,\tilde\beta = 0.247,\tilde\gamma = 0.512$.}
    \label{fig:MR1dSTFIMquad}
\end{figure}
\section{Formulary for General \texorpdfstring{$G$}{G}}
\label{SM:sec:GenGRels}
The derivation outlined in \eqnref{eqn:GenGDerivation} involves computation of the matrix element
$\bra{\lambda_\ell g_{I(\ell+1)}} e^{\Delta \tau \sum_a h_a P^a(I)}\ket{\mu_\ell g_{I\ell}} = e^{-\sum_a K_a \chi^*_a(\lambda_\ell g_{I(\ell+1)} g^{-1}_{I \ell} \mu_\ell^{-1})}$. We begin by noting that
\begin{equation}
P^a(I) = \frac{d_a}{|G|} \sum_{g_{I1},g_{I2}} \chi^*_{a}(g_{I1}g_{I2}^{-1}) \ket{g_{I1}}\bra{g_{I2}}\ .
\end{equation}
Since $P^a P^b = \delta_{ab} P^b$ ($a$ labels irreps), and $\sum_aP^a=\mathcal{I}$, we have
\begin{equation}
e^{\Delta \tau \sum_a h_a P^a(I)} = \mathcal{I} + \sum_a (e^{\Delta \tau h_a} -1) P^a(I)\ ,
\end{equation}
leading to the required matrix element
\begin{widetext}
\begin{equation}
\bra{g_{I1}} e^{\Delta \tau \sum_a h_a P^a(I)} \ket{g_{I2}} = \delta_{g_{I1} g_{I2}} + \sum_a (e^{\Delta \tau h_a} -1) \frac{d_a}{|G|} \chi^*_a(g_{I1} g^{-1}_{I2})\ .
\end{equation}
\end{widetext}
The key observation here is that this matrix element depends only on the conjugacy class of the element $g_{I1} g_{I2}^{-1}$, i.e., there are $||G||$ such quantities. These matrix elements can now be rewritten in the following fashion,
\begin{equation}
e^{-\sum_a K_a \chi^*_a(C)} = \delta_{C,[e]} + \sum_a (e^{\Delta \tau h_a} -1) \frac{d_a}{|G|} \chi^*_a(C)\ ,
\end{equation}
where $C$ is a conjugacy class of $G$, and $[e]$ is the conjugacy class consisting of the identity. There is a set of $||G||$ equations for the $||G||$ unknowns $K_a$ (recall that the number of irreps is equal to the number of conjugacy classes). The $K_a$ are real, and the classical weights positive, if the right-hand side is real and positive for every class $C$. It is real if $h_a = h_{\bar{a}}$ for every pair of complex-conjugate irreps $a$ and $\bar{a}$. For small $\Delta\tau$ it is positive for $C=[e]$, while for $C\neq[e]$ positivity requires, to leading order in $\Delta\tau$, that $\sum_a h_a d_a \chi^*_a(C) > 0$; for the TFIM this is the condition $g>0$. Monte Carlo sampling of the classical model is possible when these conditions hold. Solutions for $K_a$ for specific models are shown in \secref{SM:sec:SpecificModels}. The fourth line of \eqnref{eqn:GenGDerivation} follows immediately.

From the fourth line of \eqnref{eqn:GenGDerivation}, we perform the following manipulation (using that $\chi_a$ is a class function, the summand depends on $\lambda_\ell,\mu_\ell$ only through $\kappa_\ell=\mu_\ell^{-1}\lambda_\ell$):
\begin{widetext}
\begin{equation}
\begin{split}
& \sum_{\set{\set{g_I}_\ell},\set{\lambda_\ell,\mu_\ell}} \prod_{\ell = 0}^{L_\tau -1} e^{-\sum_{I} \sum_{a} K_a \chi^*_a(\lambda_\ell g_{I(\ell+1)} g^{-1}_{I \ell} \mu^{-1}_\ell)} e^{-\Delta \tau H_Z(\set{g_I}_\ell)}\\
\propto & \sum_{\set{\set{g_I}_\ell}} \prod_{\ell = 0}^{L_\tau -1} e^{-\Delta \tau H_Z(\set{g_I}_\ell)}  \left( \underbrace{\sum_{\kappa \in G} e^{-\sum_{I} \sum_{a} K_a \chi^*_a(\kappa\, g_{I(\ell+1)} g^{-1}_{I \ell})} }_{\equiv e^{-F(\set{g_I}_{\ell+1}, \set{g_I}_{\ell} )}}  \right)
\end{split}
\end{equation}
\end{widetext}
which explicitly defines the function $F$.
It can be checked by explicit calculation (relabel $\kappa\to\kappa g^{-1}$, respectively $\kappa\to g\kappa$, and use that $\chi_a$ is a class function) that $F(g \set{g_I}_{\ell+1}, \set{g_I}_{\ell} ) = F(\set{g_I}_{\ell+1}, g \set{g_I}_{\ell} ) = F(\set{g_I}_{\ell+1}, \set{g_I}_{\ell} )$ for all $g \in G$.

\section{Specific Models}
\label{SM:sec:SpecificModels}

\subsection{Ashkin--Teller--Potts Model}
\label{SM:sec:ATP}
The Ashkin--Teller--Potts model \cite{PhysRevB.24.5229} puts two distinct faithful representations of $\mathbb{Z}_2$ on each site, whose dynamics is governed by the following Hamiltonian ($\eta$ is the four-spin coupling),
\begin{align}
    H &= -g\sum_I\left( X_I^{\sigma} + X_I^{\sigma'} + \eta X_I^\sigma X_I^{\sigma'} \right)\nonumber \\
    &\quad- \sum_{\expect{I,J}} \left(\mathcal{J}_\sigma Z_I^\sigma Z_J^\sigma + \mathcal{J}_{\sigma'} Z_I^{\sigma'}Z_J^{\sigma'} + \eta Z_I^\sigma Z_J^\sigma Z_I^{\sigma'}Z_J^{\sigma'}\right)\ ,
    \label{eqn:Hamiltonian_ATP}
\end{align}
where $\sigma_I,\sigma'_I\in\{1,-1\}$ are the eigenvalues of $Z^\sigma_I,Z^{\sigma'}_I$. The Hamiltonian is invariant under a global flip of either of the two types of Ising spins, and under flipping both. Hence the Hamiltonian has a global $V_4$ symmetry. We restrict ourselves to the subspace carrying the identity representation of this global symmetry by imposing the constraints
\begin{align}
    X^\sigma = X^{\sigma'} = \mathcal{I}\ ,\qquad X^\sigma \equiv \otimes_IX_I^\sigma\ ,\quad X^{\sigma'} \equiv \otimes_IX_I^{\sigma'}\ .
\end{align}
This gives us the following projection operator
\begin{widetext}
\begin{align}
    P = P^\sigma P^{\sigma'} &= \frac{1}{4}(\mathcal{I} + X^\sigma) (\mathcal{I}+X^{\sigma'})
    = \frac{1}{4}\sum_{\mu,\mu'\in\{0,1\}}(X^{\sigma})^\mu(X^{\sigma'})^{\mu'}\ ,
\end{align}
\end{widetext}
and the resolution of identity in the constrained subspace
\begin{align}
    \mathcal{I}_s = \sum_{\{\sigma,\sigma'\}} P\ket{\{\sigma,\sigma'\}}\bra{\{\sigma,\sigma'\}}P\ .
\end{align}
We write down the quantum partition function of our system taking $\beta = \Delta \tau L_\tau$. We use the labels $(\lambda_\ell,\lambda'_\ell)$ and $(\mu_\ell,\mu'_\ell)$ for the powers of $X^\sigma,X^{\sigma'}$ acting on the bra and the ket respectively, and write $\{\sigma,\sigma'\}_\ell=\{\sigma_{I\ell},\sigma'_{I\ell}\}_I$.
\begin{widetext}
\begin{align}
\cZ
&=
\sum_{\substack{
\{\{\sigma,\sigma'\}_\ell,\,\lambda_\ell,\,\lambda'_\ell,\\[-2pt]
\mu_\ell,\,\mu'_\ell\}
}}
\prod_{\ell=0}^{L_\tau-1}
\bra{\{\sigma,\sigma'\}_{\ell+1}}
(X^{\sigma'})^{\lambda'_\ell} (X^\sigma)^{\lambda_\ell}
\,
e^{-\Delta\tau H}
(X^{\sigma'})^{\mu'_\ell} (X^\sigma)^{\mu_\ell}
\ket{\{\sigma,\sigma'\}_\ell}
\nonumber\\[4pt]
&=
\sum_{\substack{
\{\{\sigma,\sigma'\}_\ell,\,\lambda_\ell,\,\lambda'_\ell,\\[-2pt]
\mu_\ell,\,\mu'_\ell\}
}}
\prod_{\ell=0}^{L_\tau-1}
\bra{\{(-1)^{\lambda_\ell}\sigma_{\ell+1},\,
(-1)^{\lambda'_\ell}\sigma'_{\ell+1}\}}
e^{-\Delta\tau H}
\ket{\{(-1)^{\mu_\ell}\sigma_{\ell},\,
(-1)^{\mu'_\ell}\sigma'_{\ell}\}} .
\label{eq:Z_ATP}
\end{align}
\end{widetext}
We refer to the terms in \eqnref{eqn:Hamiltonian_ATP} containing $X$ operators as $H_X$ and those containing $Z$ operators as $H_Z$, so that the full Hamiltonian is $H = H_X+H_Z$. The terms in $H_Z$ are diagonal in the chosen basis and can be pulled out as a number, whereas the terms containing $X$ operators generate interactions between different time slices. Additionally, since every term in $H_Z$ contains an even number of $\sigma$ and $\sigma'$ spins we have
\begin{align}
    H_Z(\{(-1)^{\mu_\ell}\sigma_\ell,(-1)^{\mu'_\ell}\sigma'_\ell\}) = H_Z(\{\sigma_\ell,\sigma'_\ell\})\ .
\end{align}
After the Trotter decomposition, the partition function becomes
\begin{widetext}
\begin{align}
\cZ &=
\sum_{\substack{
\{\{\sigma,\sigma'\}_\ell,\,\lambda_\ell,\,\lambda'_\ell,\\[-2pt]
\mu_\ell,\,\mu'_\ell\}
}}
\prod_{\ell=0}^{L_\tau-1}
\bra{\{(-1)^{\lambda_\ell}\sigma_{\ell+1},\,
(-1)^{\lambda'_\ell}\sigma'_{\ell+1}\}}
e^{-\Delta\tau H_X}
\ket{\{(-1)^{\mu_\ell}\sigma_{\ell},\,
(-1)^{\mu'_\ell}\sigma'_{\ell}\}}
\,e^{-\Delta\tau H_Z(\{\sigma_\ell,\sigma'_\ell\})} .
\end{align}
As for the TFIM, we write the matrix element of $e^{-\Delta\tau H_X}$ between the time slices $\ell$ and $\ell+1$ as
\begin{align}
&\bra{\{\sigma,\sigma'\}_{\ell+1}}e^{-\Delta\tau H_X}\ket{\{\sigma,\sigma'\}_{\ell}}= C\exp\Big(K\sum_I\sigma_{I\ell}\sigma_{I(\ell+1)}
+K\sum_I\sigma'_{I\ell}\sigma'_{I(\ell+1)}
+\bar{K}\sum_I\sigma_{I\ell}\sigma'_{I\ell}\sigma_{I(\ell+1)}\sigma'_{I(\ell+1)}\Big)\ ,
\end{align}
where $K$ and $\bar{K}$ are constants (the two Ising types have the same coupling $K$ because of the symmetric form of the transverse terms), and where, in the full expression, the spin variables on the bra carry the factors $(-1)^{\lambda_\ell},(-1)^{\lambda'_\ell}$ and those on the ket $(-1)^{\mu_\ell},(-1)^{\mu'_\ell}$. The partition function then becomes (excluding overall constants such as $C$)
\begin{align}
\cZ&=
\sum_{\substack{
\{\{\sigma,\sigma'\}_\ell,\,\kappa_\ell,\,\kappa'_\ell\}
}}
\prod_{\ell=0}^{L_\tau-1}
\exp\!\Bigg(
K(-1)^{\kappa_\ell}\sum_I
\sigma_{I(\ell+1)}\sigma_{I\ell}
+K(-1)^{\kappa'_\ell}\sum_I\sigma'_{I(\ell+1)}\sigma'_{I\ell}
\nonumber\\[2pt]
&\qquad
+\bar{K}(-1)^{\kappa_\ell+\kappa'_\ell}\sum_I
\sigma_{I(\ell+1)}\sigma'_{I(\ell+1)}
\sigma_{I\ell}\sigma'_{I\ell}
\Bigg)
\,e^{-\Delta\tau H_Z(\{\sigma_\ell,\sigma'_\ell\})} ,
\label{eq:Z_detailed}
\end{align}
where we have used that $\lambda_\ell,\mu_\ell$ always appear in the combination $\kappa_\ell=\lambda_\ell+\mu_\ell \bmod 2$, and $\lambda'_\ell,\mu'_\ell$ in the combination $\kappa'_\ell=\lambda'_\ell+\mu'_\ell \bmod 2$, so that we may switch the sums to these combinations. We simplify the expressions by defining
\begin{align}
    &\mathcal{A}_\sigma(\ell)=K\sum_I\sigma_{I\ell}\sigma_{I(\ell+1)}\ , \\
    &\mathcal{A}_{\sigma'}(\ell)=K\sum_I\sigma'_{I\ell}\sigma'_{I(\ell+1)}\ , \\
    &\mathcal{A}_{\sigma\sigma'}(\ell)=\bar{K}\sum_I \sigma_{I\ell}\sigma'_{I\ell}\sigma_{I(\ell+1)}\sigma'_{I(\ell+1)}\ .
\end{align}
Summing over $\kappa_\ell$ and $\kappa'_\ell$ we get
\begin{align}
\cZ
&\propto \sum_{\{\sigma,\sigma'\}_\ell} e^{-\Delta\tau\sum_\ell H_Z(\{\sigma,\sigma'\}_\ell)}
   \prod_{\ell=0}^{L_\tau - 1} \bigg(
   e^{\mathcal{A}_\sigma+\mathcal{A}_{\sigma'}+\mathcal{A}_{\sigma\sigma'}}
 + e^{-\mathcal{A}_{\sigma}-\mathcal{A}_{\sigma'}+\mathcal{A}_{\sigma\sigma'}}
   + e^{-\mathcal{A}_\sigma+\mathcal{A}_{\sigma'}-\mathcal{A}_{\sigma\sigma'}} + e^{\mathcal{A}_{\sigma}-\mathcal{A}_{\sigma'}-\mathcal{A}_{\sigma\sigma'}} \bigg)\nonumber\\
&= \sum_{\{\sigma,\sigma'\}_\ell} e^{-\Delta\tau\sum_\ell H_Z(\{\sigma,\sigma'\}_\ell)}
   \prod_{\ell=0}^{L_\tau - 1} 4\bigg(
   \cosh \mathcal{A}_\sigma(\ell)\cosh \mathcal{A}_{\sigma'}(\ell)\cosh \mathcal{A}_{\sigma\sigma'}(\ell)
   + \sinh \mathcal{A}_\sigma(\ell)\sinh \mathcal{A}_{\sigma'}(\ell)\sinh \mathcal{A}_{\sigma\sigma'}(\ell)\bigg)\ .
\end{align}
Thus the action we get for the corresponding $(d+1)$-dimensional classical model is
\begin{align}
    S[\{\sigma,\sigma'\}] &= -\Delta\tau\sum_{\ell}\sum_{\expect{I,J}} \Big(\mathcal{J}_\sigma\,\sigma_{I\ell}\sigma_{J\ell}+ \mathcal{J}_{\sigma'}\,\sigma'_{I\ell}\sigma'_{J\ell} + \eta\,\sigma_{I\ell}\sigma'_{I\ell}\sigma_{J\ell}\sigma'_{J\ell}\Big)\nonumber \\ &\quad - \sum_\ell \ln\Big(\cosh{\mathcal{A}_\sigma(\ell)}\cosh{\mathcal{A}_{\sigma'}(\ell)}\cosh{\mathcal{A}_{\sigma\sigma'}(\ell)} +  \sinh{\mathcal{A}_\sigma(\ell)}\sinh{\mathcal{A}_{\sigma'}(\ell)}\sinh{\mathcal{A}_{\sigma\sigma'}(\ell)}\Big)\ .
    \label{eqn:Action_ATP}
\end{align}
\end{widetext}
The $V_4$ subsystem symmetry in the above classical action manifests as follows. On flipping $\{\sigma_{I\ell}\}_I$ we see that $\mathcal{A}_\sigma(\ell) \to -\mathcal{A}_\sigma(\ell)$ and $\mathcal{A}_{\sigma\sigma'}(\ell)\to -\mathcal{A}_{\sigma\sigma'}(\ell)$, and on flipping $\{\sigma'_{I\ell}\}_I$ we see that $\mathcal{A}_{\sigma'}(\ell)\to -\mathcal{A}_{\sigma'}(\ell)$ and $\mathcal{A}_{\sigma\sigma'}(\ell)\to -\mathcal{A}_{\sigma\sigma'}(\ell)$. Hence, both these operations separately keep the action invariant and generate the group $V_4$. With $x\equiv g\Delta\tau$, the relations between the parameters of \eqnref{eqn:Hamiltonian_ATP} and those of \eqnref{eqn:Action_ATP} are
\begin{align}
    e^{4K} &= \dfrac{2+e^{2x(\eta-1)}+e^{2x(\eta+1)}}{-2 +e^{2x(\eta-1)}+e^{2x(\eta+1)} }\ , \\
    e^{4\bar{K}} &= \dfrac{1 + 2e^{4x} + e^{8x} - 4e^{-4x(\eta-1)}}{(e^{4x}-1)^2}\ .
\end{align}

\subsection{\texorpdfstring{$S_3$}{S3} Model}
\label{SM:sec:S3}
Consider the following Hamiltonian \cite{PhysRevB.28.2785,potts1952some}:
\begin{align}
    H = -\sum_{\expect{I,J}} \left(Z_I^\dagger Z_{J} + Z_IZ_{J}^\dagger\right) - g\sum_{I}\left(X_I + X_I^\dagger\right)\ .
\end{align}
The Hilbert space at every site is $3$-dimensional, and we denote its basis by $\{\ket{0},\ket{1},\ket{2}\}$. The actions of the operators on the above basis states are
\begin{align}
    Z\ket{n} &= \omega^n\ket{n}\ , \\
    X\ket{n} &= \ket{n+_31}\ ,
\end{align}
where the addition is modulo $3$ and $\omega=e^{2\pi\ci/3}$ is a cube root of unity. The above Hamiltonian is invariant under the operation of two separate non-commuting operators, one being $S$, defined as
\begin{align}
    S = \otimes_I X_I\ ,
\end{align}
the other being $C=\otimes_IC_I$, whose action on the basis states is defined as
\begin{align}
    C_I\ket{n} = \ket{-_3n}\ .
\end{align}
It can be seen that
\begin{align}
    &S^{-1}Z_IS = \omega Z_I\ , \quad\quad &&S^{-1}X_IS = X_I\ , \\
    &CZ_IC = Z_I^\dagger\ , \quad\quad &&CX_IC = X_I^\dagger\ .
\end{align}
The above transformations show that the Hamiltonian is invariant under these operations separately. We also have $S^3 = C^2 = \mathcal{I}$ and $CS = S^{-1}C$. Hence, these two operators generate $S_3$, with the elements $R(\gamma)$, $\gamma\in S_3$, being the products $S^kC^j$. The constraint operator is the global $S_3$ projector onto the identity irrep ($A_1$),
\begin{align}
    P_{A_1}=\frac{1}{6}\sum_{\gamma\in S_3}R(\gamma)\ ,
\end{align}
and \emph{not} a product of local projectors. Working in the basis in which the $Z_I$ operators are diagonal, we now determine the classical counterpart of the $X_I+X_I^\dagger$ operators in the $(d+1)$-dimensional mapping. At each site we can write $X_I+X_I^\dagger$ as a linear combination of the projection operators onto the irreducible representations of $S_3$ contained in the $3$-dimensional site representation,
\begin{align}
    X_I+X_I^\dagger = h_{A_1}P_{A_1,I} + h_EP_{E,I}\ ,
\end{align}
with $P_{A_1,I}=\frac{1}{3}(\mathcal{I}+X_I+X_I^2)$ and $P_{E,I}=\mathcal{I}-P_{A_1,I}$. The equality holds with $h_{A_1} = 2$ and $h_E=-1$. Here $P_{A_1,I}$ and $P_{E,I}$ are the projectors onto the identity and the standard irreps, respectively; the sign irrep $A_2$ does not occur in the $3$-dimensional representation. Now we can exponentiate to get (with $x=g\Delta\tau$)
\begin{align}
    e^{x (X_I+X_I^\dagger)} = e^{2x}P_{A_1,I} + e^{-x}P_{E,I}\ ,
\end{align}
which in matrix form reads
\begin{widetext}
\begin{align}
    e^{x (X_I+X_I^\dagger)} = \frac{1}{3}\Big(\mathcal{I}\,(e^{2x}+2e^{-x}) + (X_I+ X_I^2)(e^{2x}-e^{-x}) \Big)\ .
    \label{eqn:S3_XX_breakintoP}
\end{align}
We write the matrix elements in the form
\begin{align}
    \bra{n'}e^{x (X+X^\dagger)}\ket{n} \propto e^{K\left(\omega^{n'-n} + \omega^{n-n'}\right)}\ ,
    \label{eqn:S3_XXclassical_map}
\end{align}
with $K>0$. Given two states $\ket{n}$ and $\ket{n'}$ we are only interested in whether $n'-_3n=0$. If so, the right-hand side is $e^{2K}$, otherwise it is $e^{K(\omega+\omega^*)}=e^{-K}$. This is consistent with \eqnref{eqn:S3_XX_breakintoP}, where we get a different result if $n'-_3n=0$ and another result otherwise, and fixes
\begin{align}
    e^{3K} = \dfrac{e^{2x}+2e^{-x}}{e^{2x}-e^{-x}}\ .
\end{align}
We write $z_{I\ell}=\omega^{n_{I\ell}}$. On implementing the constraint we must deal with terms of the form
\begin{align}
   \sum_{\lambda,\mu\in S_3} \bra{\{R_I(\lambda)n_I\}_{\ell+1}}e^{-\Delta\tau H_X}\ket{\{R_I(\mu)n_I\}_{\ell}}\ ,
\end{align}
where $R_I(\lambda)$ acts as $n\to n+k$ or $n\to -n+k$. These depend only on $\kappa=\mu^{-1}\lambda\in S_3$, so we can combine $\lambda$ and $\mu$ into a single sum over $\kappa$. We again expand the quantum partition function to get the classical model, using the resolution of identity
\begin{align}
    \mathcal{I}_s = \sum_{\{n\}}P_{A_1}\ket{\{n\}}\bra{\{n\}}P_{A_1}\ ,
\end{align}
which gives the partition function
\begin{align}
    \cZ = \sum_{\{\{n_I\}_\ell,\lambda_\ell,\mu_\ell\}}\prod_\ell\bra{\{R_I(\lambda_\ell)n_I\}_{\ell+1}}e^{-\Delta\tau H}\ket{\{R_I(\mu_\ell)n_I\}_\ell}\ ,
\end{align}
where $\{n_I\}_\ell$ denotes the configuration on time slice $\ell$. We define $H_Z = -\sum_{\expect{I,J}} (Z_I^\dagger Z_{J} + Z_IZ_{J}^\dagger)$ and $H_X = - g\sum_{I}(X_I + X_I^\dagger)$ and perform the Trotter decomposition. We also note that $H_Z(\{R_I(\mu)n_I\}_\ell) = H_Z(\{n_I\}_\ell)$. This gives
\begin{align}
    \cZ = &\sum_{\{\{n_I\}_\ell,\lambda_\ell,\mu_\ell\}}\prod_\ell\bra{\{R_I(\lambda_\ell)n_I\}_{\ell+1}}e^{-\Delta\tau H_X}\ket{\{R_I(\mu_\ell)n_I\}_\ell}\,e^{-\Delta\tau H_Z(\{n_I\}_\ell)}\ .
\end{align}
We use the form of \eqnref{eqn:S3_XXclassical_map} for $e^{-\Delta\tau H_X}$ and sum over $\kappa\in S_3$. The three translations $\kappa=k\in\mathbb{Z}_3$ ($n\to n+k$) and the three reflections ($n\to -n+k$) give
\begin{align}
    \cZ \propto &\sum_{\{\{z_{I}\}_\ell\}} \prod_\ell\Bigg[e^{-\Delta\tau H_Z(\{z_I\}_\ell)}\Bigg(\sum_{k=0}^{2}e^{K\sum_I\left(\omega^{k} z_{I(\ell+1)}z^*_{I\ell}+\mathrm{c.c.}\right)}
    +\sum_{k=0}^{2}e^{K\sum_I\left(\omega^{k} z_{I(\ell+1)}z_{I\ell}+\mathrm{c.c.}\right)}\Bigg)\Bigg]\ ,
\end{align}
where c.c. denotes the complex conjugate. Writing the above as the action of the classical model we get
\begin{align}
    S = &-\Delta\tau \sum_{\ell}\sum_{\expect{I,J}} \left(z^*_{I\ell}z_{J\ell} + z_{I\ell}z^*_{J\ell}\right)\nonumber\\&\quad -\sum_\ell \ln\Bigg(\sum_{k=0}^{2}e^{K\sum_I\left(\omega^{k} z_{I(\ell+1)}z^*_{I\ell}+\mathrm{c.c.}\right)}
    +\sum_{k=0}^{2}e^{K\sum_I\left(\omega^{k} z_{I(\ell+1)}z_{I\ell}+\mathrm{c.c.}\right)}\Bigg)\ .
\end{align}
\end{widetext}
The $S_3$ subsystem symmetry is manifest in the above classical action: on any time slice $\ell$ the action is invariant under $z_{I\ell}\to z^*_{I\ell}$ (i.e., $n_{I\ell}\to-_3n_{I\ell}$) as well as under $z_{I\ell}\to\omega z_{I\ell}$ (i.e., $n_{I\ell}\to n_{I\ell}+_31$), since these transformations merely permute the six terms inside the logarithm. The value of $K>0$ is given by solving the equation above, $e^{3K}=(e^{2g\Delta\tau}+2e^{-g\Delta\tau})/(e^{2g\Delta\tau}-e^{-g\Delta\tau})$.

\section{Discussion for a Lie Group \texorpdfstring{$G$}{G}}
\label{SM:sec:LieGroup}

In this section we argue that the equivalence between a $d$-dimensional quantum system with a $G$-symmetric Hamiltonian defined on a $G$-singlet Hilbert space and a classical system in $d+1$ dimensions with a $G$ subsystem symmetry also extends to the case where $G$ is a compact Lie group. The demonstration for a general compact Lie group $G$, which requires the Peter--Weyl theorem \cite{Simon1996}, will be taken up elsewhere; here we demonstrate it for the simplest compact Lie group, $U(1)$. Consider a $d$-dimensional lattice where the sites $I$ carry a local Hilbert space with a regular representation of $U(1)$ with states $\ket{\theta_I}, \theta_I \in [0,2\pi)$; an element $\alpha \in U(1)$ acts globally via $R(\alpha)\ket{\theta_I} = \ket{\theta_I + \alpha}$, where the addition is modulo $2\pi$. Analogous to the main text, we define $Z$ operators at each site as
\[
Z_m(I) = \int_0^{2\pi}\frac{\D{\theta_I}}{2 \pi} e^{\ci m \theta_I} \ket{\theta_I} \bra{\theta_I}, \;\;\; m \in \Integers\ ,
\]
where $m$ labels the irreducible representations of $U(1)$, and

\[
H_X(I) = \sum_{n_I \in \Integers} h_{n_I} \ket{n_I} \bra{n_I} 
\]
where $h_{n_I}$ are real numbers that depend only on the value of $n_I$ and not on $I$ (we assume translational invariance for simplicity; it is not essential); the state $\ket{n_I}$ at $I$ is defined as
\[
\ket{n_I} = \frac{1}{\sqrt{2 \pi}} \int \D{\theta_I} e^{-\ci n_I \theta_I} \ket{\theta_I}\ .
\]
The Hamiltonian is defined as
\[
\begin{split}
H = & \underbrace{\sum_{m \in \Integers} -\mathcal{J}_m \sum_{\expect{I,J}}\left( Z^\dagger_m(I) Z_m(J) + \textup{h.~c.} \right)}_{H_Z} \\
 & + \underbrace{\sum_I H_X(I)}_{H_X}\ .
\end{split}
\]
The basis states of the singlet sector are defined by
\[
\sket{\set{\theta_I}} =  \int_{\alpha \in U(1)} \frac{\D{\alpha}}{2 \pi} \, R(\alpha) \ket{\set{\theta_I}}\ .
\]
Proceeding in the same way as in the main text for a general group (see \eqnref{eqn:GenGDerivation}), we obtain
\[
\cZ \propto \int \prod_{I\ell} \frac{\D{\theta_{I\ell}}}{2\pi}  \exp\left(-\underbrace{ \sum_{\ell=0}^{L_\tau-1} \left( \Delta \tau H_Z(\set{\theta_{I \ell}}) + F(\set{\theta_{I(\ell+1)}}, \set{\theta_{I\ell}}) \right)}_{S[\set{\theta_{I \ell}}]}\right)\ .
\]
The key step in obtaining this result is
\[
\bra{\theta_{I(\ell+1)}} e^{-\Delta \tau H_X(I)}\ket{\theta_{I\ell}} = e^{-K(\theta_{I(\ell+1)} - \theta_{I\ell})}\ ,
\]
where $K(x)$ is a well-defined real function if $h_n = h_{-n}$ and $e^{-\Delta \tau h_0} > \sum_{n \ne 0} e^{-\Delta \tau h_n}$ (sufficient condition). Now the function $F$ is obtained as
\[
e^{-F(\set{\theta_{I(\ell+1)}}, \set{\theta_{I\ell}})} = \int \frac{\D{ \alpha_\ell}}{2 \pi} e^{- \sum_{I} K(\theta_{I(\ell+1)} - \theta_{I \ell} - \alpha_{\ell})}\ ,
\]
which establishes the subsystem symmetry of the action $S$.

The singlet Monte Carlo method extends to this case. The Metropolis step changes $\theta_{I\ell}$ to a randomly chosen angle $\tilde{\theta}_{I\ell}$, and the alignment can be defined for any $m \neq 0$ as
\[
A_m(\ell) = \frac{1}{L^d} \sum_I e^{\ci m (\theta_{I(\ell+1)} - \theta_{I\ell})}\ .
\]
Subsystem symmetry demands that $\expect{A_m(\ell)} = 0$, which can be achieved by alignment moves $\set{\theta_I}_\ell \to \set{\theta_I + \alpha}_\ell$ with a random $\alpha \in [0,2\pi)$.
\fi %END OF SUPPLEMENTAL MATERIAL
\end{document}